\documentclass[trackchanges,twocolumn]{aastex701}

\usepackage{multirow}
\usepackage{amsmath}

\begin{document}
\title{Ionization Signature of Circumstellar Material around the Class I Protostar Elias~29 \\ Probed by XRISM/Resolve Fe K$\alpha$ Spectroscopy}

\author[orcid=0000-0003-3085-304X]{Shun Inoue}
\affiliation{Department of Physics, Kyoto University, Kitashirakawa-Oiwake-cho, Sakyo-ku, Kyoto, 606-8502, Japan}
\email[show]{inoue@cr.scphys.kyoto-u.ac.jp}  

\author[orcid=0000-0003-1244-3100]{Teruaki Enoto} 
\affiliation{Department of Physics, Kyoto University, Kitashirakawa-Oiwake-cho, Sakyo-ku, Kyoto, 606-8502, Japan}
\affiliation{RIKEN Center for Advanced Photonics, 2-1 Hirosawa, Wako, Saitama 351-0198, Japan}
\email{enoto.teruaki.2w@kyoto-u.ac.jp}

\author[orcid=0000-0002-0197-8751]{Yoko Oya} 
\affiliation{Center for Gravitational Physics, Yukawa Institute for Theoretical Physics, Kyoto University, Oiwake-cho, Kitashirakawa, Sakyo-ku, Kyoto-shi, Kyoto-fu 606-8502, Japan}
\email{}

\author[orcid=0000-0003-3882-3945]{Shinsuke Takasao} 
\affiliation{Humanities and Sciences/Museum Careers, Musashino Art University, Kodaira, Tokyo 187-8505, Japan}
\email{}

\author[orcid=0000-0003-1518-2188]{Hiroyuki Uchida} 
\affiliation{Institute of Space and Astronautical Science (ISAS), Japan Aerospace Exploration Agency (JAXA), 3-1-1 Yoshino-dai, Chuo-ku,
Sagamihara, Kanagawa 252-5210, Japan}
\email{uchida@cr.scphys.kyoto-u.ac.jp}

\author[orcid=0000-0002-0412-0849]{Yuta Notsu} 
\affiliation{Laboratory for Atmospheric and Space Physics, University of Colorado Boulder, 3665 Discovery Drive, Boulder, CO 80303, USA}
\affiliation{National Solar Observatory, 3665 Discovery Drive, Boulder, CO 80303, USA}
\email{yuta.notsu@colorado.edu}

\author[orcid=0000-0002-2026-8157]{Kenji Furuya} 
\affiliation{RIKEN Pioneering Research Institute, 2-1 Hirosawa, Wako, Saitama 351-0198, Japan}
\email{}

\author[orcid=0000-0003-2493-912X]{Shota Notsu} 
\affiliation{Department of Earth and Planetary Science, Graduate School of Science, The University of Tokyo, 7-3-1 Hongo, Bunkyo-ku, Tokyo 113-0033, Japan}
\affiliation{RIKEN Pioneering Research Institute, 2-1 Hirosawa, Wako, Saitama 351-0198, Japan}
\email{}

\author[orcid=0000-0003-2670-6936]{Hirokazu Odaka} 
\affiliation{Department of Earth and Space Science, Graduate School of Science, The University of Osaka, 1-1 Machikaneyama, Toyonaka,
Osaka 560-0043, Japan}
\affiliation{Forefront Research Center, Graduate School of Science, The University of Osaka, 1-1 Machikaneyama, Toyonaka, Osaka
560-0043, Japan}
\email{}

\author[orcid=0000-0002-6797-2539]{Ryota Tomaru} 
\affiliation{Faculty of Natural Sciences, National Institute of Technology,
Kure College, 2-2-11 Agaminami, Kure, Hiroshima 737-8506, Japan}
\email{}

\author[orcid=0000-0003-1130-5363]{Masayoshi Nobukawa} 
\affiliation{Faculty of Education, Nara University of Education, Takabatake-cho, Nara, Nara, 630-8502, Japan}
\email{}

\author[orcid=0000-0002-0169-3211]{Haruka Washinoue} 
\affiliation{RIKEN Pioneering Research Institute, 2-1 Hirosawa, Wako, Saitama 351-0198, Japan}
\email{}

\author[orcid=0009-0005-0819-0819]{Marina Yoshimoto} 
\affiliation{Department of Physics, Ehime University, 2-5 Bunkyo-cho, Matsuyama, Ehime 790-8577, Japan}
\email{}

\author[orcid=0000-0002-5504-4903]{Takeshi Go Tsuru} 
\affiliation{Department of Physics, Kyoto University, Kitashirakawa-Oiwake-cho, Sakyo-ku, Kyoto, 606-8502, Japan}
\email{}


\begin{abstract}
X-ray activity of protostars and T tauri stars is suggested to induce chemical reactions in the protoplanetary disk and envelope, and thus affects planet formation. 
While simulation-based studies have advanced in this field, direct observational constraints remain limited.
The fluorescent Fe K$\alpha$ emission at 6.4 keV produced when the disk and envelope are irradiated by X-rays from the central protostar provides a direct probe of the X-ray ionization processes in these circumstellar materials.
Here, we present the results of the 106 ks high-energy-resolution X-ray spectroscopic observation of the Class I protostar Elias 29 in the $\rho$ Ophiuchi L1688 star-forming region with XRISM/Resolve.
The Fe K$\alpha$ emission from Elias~29 can be modeled with an unshifted neutral component and a possible redshifted component ($-6^{+2}_{-2}$~eV), with respective equivalent widths of $32^{+29}_{-23}$ and $26^{+26}_{-19}$~eV (90\% confidence intervals).
This could reflect fluorescence from multiple low-ionized Fe charge states, including $q=7$--$8$.
We calculated the photoionization equilibrium in the protoplanetary disk and envelope with the one-dimensional radiative-transfer code Cloudy.
Within the adopted disk/envelope model, X-ray photoionization and galactic cosmic-ray ionization alone cannot account for the presence of these low-ionized Fe ions.
This discrepancy may partly arise from the neglect of X-ray scattering in the disk, while additional ionization by stellar energetic particles remains another possibility.
Alternatively, jet motion cannot be ruled out as the origin of the redshift.
\end{abstract}

\keywords{\uat{X-ray astronomy}{1810} --- \uat{Star forming regions}{1565} --- \uat{X-ray stars}{1823} --- \uat{Protostars}{1302} --- \uat{Stellar X-ray flares}{1637} --- \uat{Protoplanetary disks}{1300}}


\section{Introduction} 

The chemical composition, ionization, and dispersal of protoplanetary disks are important factors in planet formation.
X-ray irradiation from protostars and T Tauri stars can alter disk and envelope chemistry, including the abundances of water and organic molecules, and affect their ionization and thermodynamics \citep[e.g.,][]{Ercolano_2013, Ercolano_2014, Ercolano_2016, Cleeves_2017, Ercolano_2017a, Ercolano_2017b, Ercolano_2018, Waggoner_2019, Ercolano_2021, Notsu_2021, Waggoner_2022, Ercolano_2023}.
Although coronal X-ray and UV emissions and their effects have been extensively investigated through theoretical modeling \citep[e.g.,][]{Ercolano_2013, Furuya_2013, Washinoue_2024, Shoda_2025}, direct observational constraints remain limited.


The Fe K$\alpha$ line at $\sim 6.4$~keV ($2p \rightarrow 1s$) has been detected in pre-main-sequence stars, particularly during their stellar flares \citep{Imanishi_2001, Favata_2005, Hamaguchi_2005, Tsujimoto_2005, Giardino_2007, Czesla_2010, Hamaguchi_2010, Stelzer_2011, Pillitteri_2019, Vievering_2019, Grosso_2020, Castro_2024}.
This spectral feature can serve as an observational tracer of the ionization of circumstellar envelopes and disks by X-rays from the stellar corona. 
The Fe K$\alpha$ line is produced by inner-shell ionization of neutral or low-ionized iron when cool material, such as circumstellar envelopes and disks, is irradiated by X-ray photons from the stellar corona with energies exceeding the Fe K-shell binding energy of 7.11~keV. The resulting K-shell vacancies are then filled through radiative transitions.

The key question is whether such Fe K$\alpha$ line arises from neutral or low-ionized iron. 
If the Fe K$\alpha$ emission is found to arise from low-ionized iron, this would provide observational evidence that the disk and/or envelope are ionized.
The centroid energy of the Fe K$\alpha$ line depends on the ionization degree, $q$. 
\citet{Nagai_2026} showed that, as the 3$d$ electrons are progressively removed from $q=3$ to $q=8$ the resulting changes in the electronic structure and electron screening modify the 1$s$ and 2$p$ binding energies, leading to a redshift of the Fe K$\alpha$ centroid energy by up to 4 eV.
The high-resolution spectroscopy with X-ray microcalorimeter Resolve \citep{Kelley_2025, Ishisaki_2025} onboard X-Ray Imaging and Spectroscopy Mission \citep[XRISM;][]{Tashiro_2025} enables us to detect this energy shift of the Fe K$\alpha$ line for the first time \citep[e.g.,][]{Mochizuki_2024, Nagai_2026, Ito_2026}.

In this study, we present the first XRISM results on the detailed Fe K-shell line structure of the protostar Elias~29 \citep{Elias_1978}, located in the L1688 star-forming region of the $\rho$ Ophiuchi molecular cloud \citep{Loren_1990}. We describe the observations and data reduction in Section~\ref{sec:observation_reduction} and present the spectral analysis and results in Section~\ref{sec:analysis_result}. 
We discuss the implications of our results and summarize conclusions in Section~\ref{sec:discussion} and \ref{sec:conclusion}, respectively. Unless otherwise stated, all uncertainties are quoted at the 90\% confidence level.

\begin{figure*}[]
 \begin{center}
  \includegraphics[width=18cm]{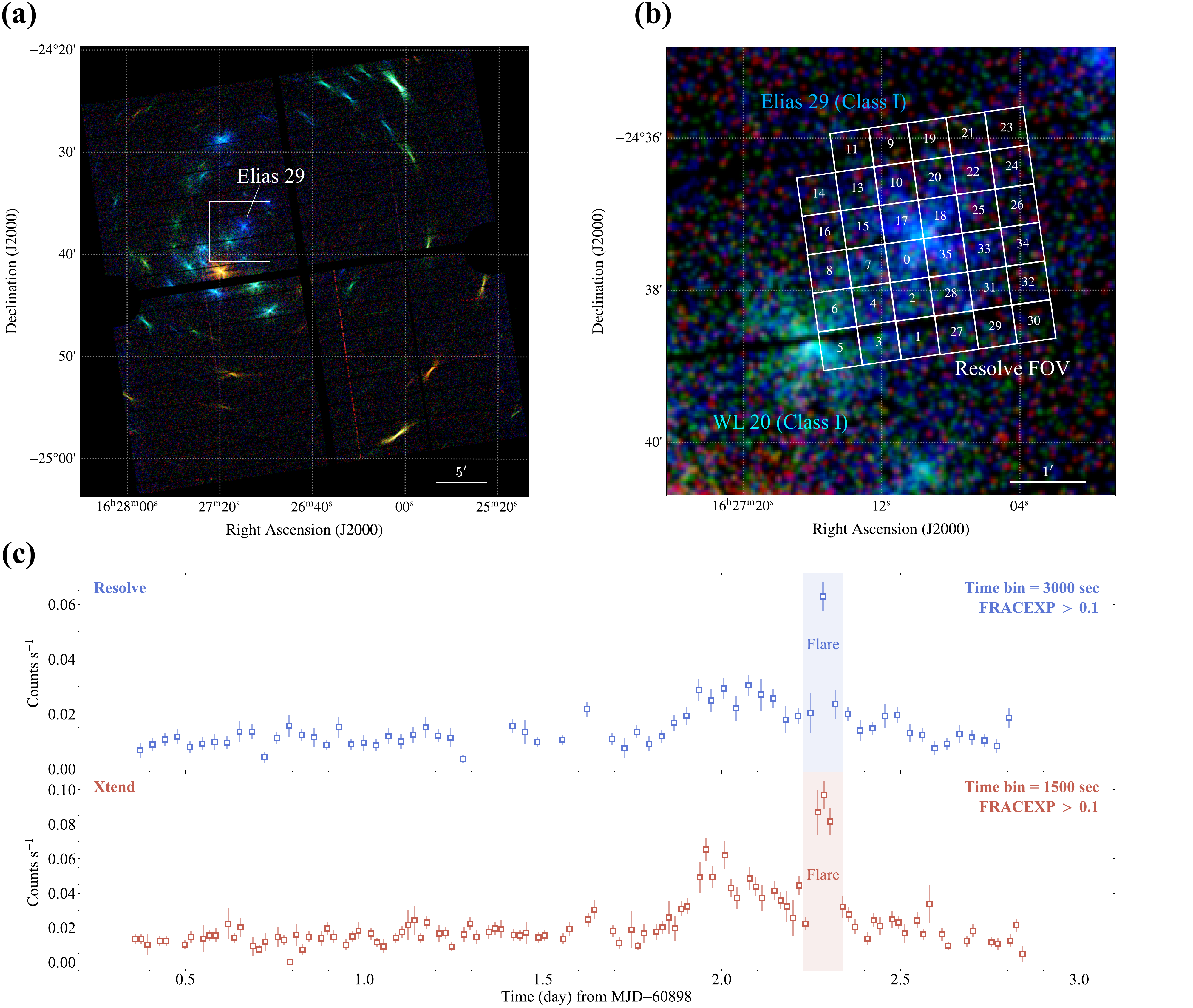}
  \caption{(a) Xtend RGB image of the L1688 dark cloud in the $\rho$ Ophiuchi star-forming region. Red, green, and blue represent photons in the 0.3--1.0, 1.0--3.0, and 3.0--8.0~keV bands, respectively. The white square represents the region enlarged in panel b. (b) Enlarged image of the region around Elias~29, overlaid with the field of view of each Resolve pixel. The Resolve pixel numbers are indicated. (c) Resolve and Xtend light curves in the 2.0--10.0~keV band after standard screening. The time origin, MJD~60898, corresponds to 2025 August 11 at 00:00~UT. The time-bin sizes are 3000 and 1500~s for the Resolve and Xtend, respectively. The shaded regions represent a flare time.}
  \label{fig:obs_overview}
 \end{center}
\end{figure*}

\section{Observation and Data Reduction} \label{sec:observation_reduction}

\subsection{Elias 29}\label{subsec:Elias29}

Elias~29 (WL~15 or YLW~79) is a Class~I protostar \citep{Elias_1978, Wilking_1983, Young_1986} located in the L1688 star-forming region of the $\rho$ Ophiuchi molecular cloud \citep{Loren_1990}. 
Throughout this work, we adopt a distance of $d=137$~pc to Elias~29 \citep{Oya_2019}.
From the infrared observations, Elias 29 has been considered to be a heavily embedded Class I source in a late accretion phase \citep{Wilking_1989, Andre_1994, Greene_1996, Saraceno_1996, Boogert_2000}.
While several estimates of the protostellar mass of Elias~29 have been reported \citep{Lommen_2008, Rocha_2015}, we adopt a mass of $0.8$--$1.0$ $M_{\odot}$ inferred from ALMA observations \citep{Oya_2019} in this study.
The disk inclination angle has been adopted as $i_{\mathrm{d}}=60^\circ$ in infrared radiative-transfer modeling \citep{Rocha_2015}, while a highly inclined configuration ($i_{\mathrm{d}}\geq65^\circ$) was assumed in the analysis of ALMA observations \citep{Oya_2019}, where $i_{\mathrm{d}}=0^\circ$ corresponds to a face-on disk.

Since the early detection of the X-ray emission from the $\rho$ Ophiuchi Molecular Cloud \citep{Koyama_1987, Koyama_1992, Koyama_1994, Kamata_1997}, Elias 29 has been known as an X-ray source with its X-ray luminosity of $\sim 10^{30}$ erg s$^{-1}$ \citep{Imanishi_2001, Imanishi_2003, Favata_2005, Pillitteri_2019, Vievering_2019}.
The XMM Newton EPIC-PN low-resolution spectroscopy has detected highly-ionized ($\sim 6.7$ keV) and fluorescent ($\sim 6.4$ keV) Fe K-shell emission lines of Elias 29 \citep{Pillitteri_2019}. 
A notable feature of Elias~29 is that the fluorescent Fe K$\alpha$ line is detected even during the ``quiescent phase,'' when no clear stellar flares are present \citep{Favata_2005, Giardino_2007,  Pillitteri_2019}, while this line is detected only during flares on many other pre-main seuqnce stars \citep[e.g.,][]{Tsujimoto_2005}.

Recent ALMA observations have revealed the unique molecular composition of Elias 29, extremely low levels of molecules such as methanol and water \citep{Oya_2019, Harsono_2020}, which might be caused by X-ray induced destruction \citep{Notsu_2021}.
The unique X-ray property of Elias 29 in Fe K-shell bands could be related to the unusual molecular composition described above.

\subsection{Observation}\label{subsec:observation}
XRISM is equipped with two X-ray instruments, the CCD camera Xtend \citep{Noda_2025, Uchida_2025} and the microcalorimeter Resolve \citep{Kelley_2025, Ishisaki_2025}. Xtend covers the 0.4--13~keV energy range and provides wide-field imaging spectroscopy with a field of view of $38.5 \times 38.5$~arcmin$^{2}$ and an energy resolution of 170--180~eV at 6~keV \citep{Uchida_2025}. Resolve covers the 1.7--12~keV energy range and provides high-resolution spectroscopy with an energy resolution of 4.5~eV at 6~keV \citep{Porter_2025} and a field of view of $3.1 \times 3.1$~arcmin$^{2}$ \citep{Tashiro_2025}.

Elias 29 was observed by XRISM as a Cycle~1 Guest Observer (GO) target (PI: Shun Inoue) from 2025 August 11 08:07:04 to August 13 20:16:04 (UT) with the total exposure time of 115 ks (ObsID: 201047010).
Xtend was operated in full-window mode.
Resolve was operated with the gate valve closed and no additional filters inserted.
The XRISM GPS signal receiver was restarted at 16:46 UT on 2025 August 10, immediately before the observation\footnote{\url{https://xrism.isas.jaxa.jp/research/observers/operation_log/Satellite/index.html}}.
Then, during the observation, the time system was switched from the Satellite Management Unit \citep[SMU; ][]{Terada_2025} time system to the GPS time system. 

\begin{figure*}[]
 \begin{center}
  \includegraphics[width=\textwidth]{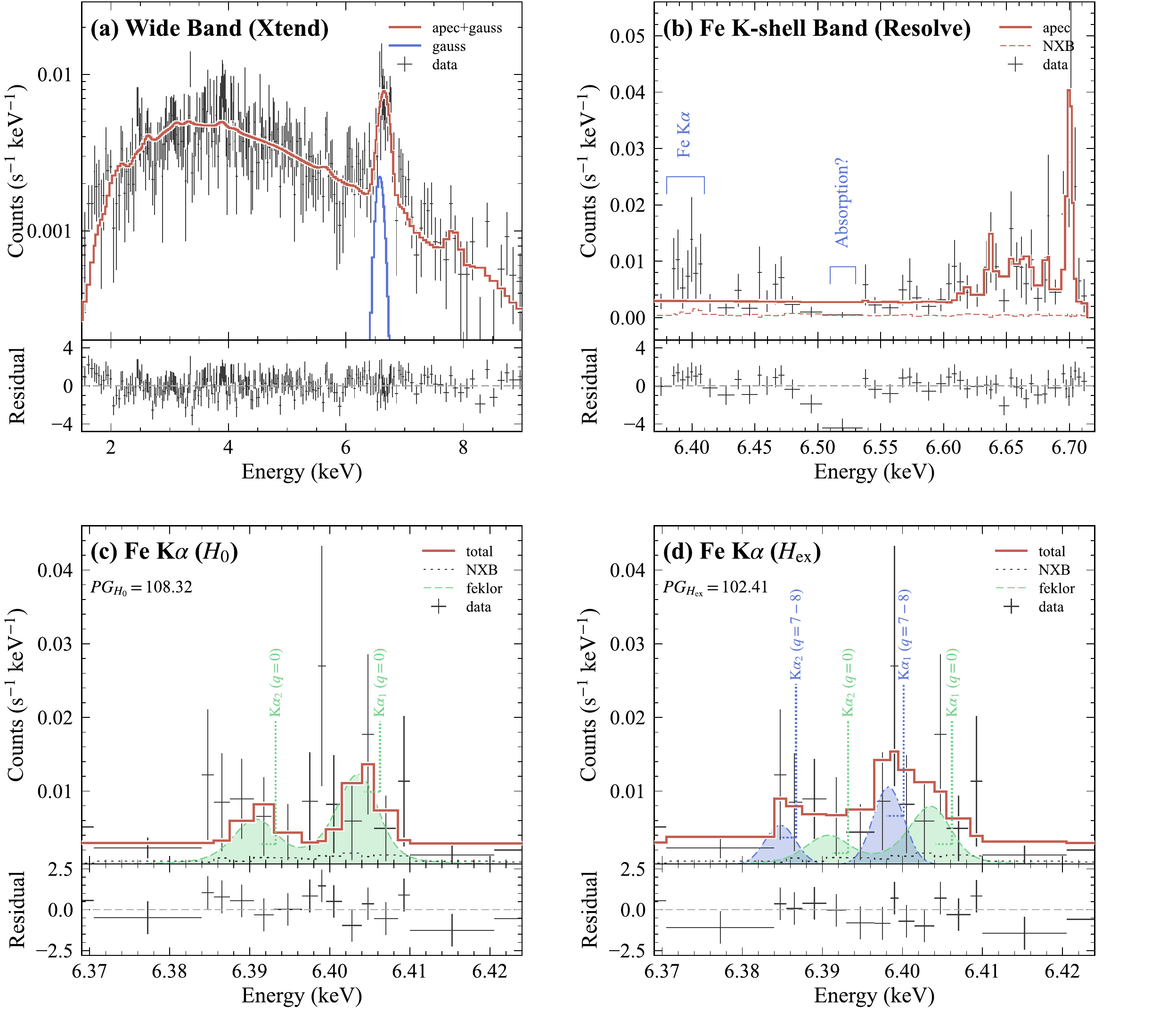}
  \caption{(a) The Xtend broadband (1--9~keV) spectrum. The red solid line shows the CIE model including absorption and the Fe K$\alpha$ fluorescence line, \texttt{tbabs*(apec+gauss)}. (b) The Resolve Fe-band (6.36--6.72~keV) spectrum. The red solid line shows the CIE model (\texttt{apec}) fitted to the Fe~XXV band (6.50--6.72~keV), and the red dashed line shows the NXB spectrum. (c) Enlarged Resolve spectrum around the Fe K$\alpha$ line fitted with the $H_{0}$ model. (d) Enlarged Resolve spectrum around the Fe K$\alpha$ line fitted with the $H_{\mathrm{ex}}$ model. 
  The lower subpanels show normalized residuals, defined as the data--model differences divided by the uncertainties used for plotting.
  \label{fig:spectra}}
 \end{center}
\end{figure*}

\begin{table*}[t!]
\caption{Best-fit parameters of the Xtend wide-band and Resolve Fe-band spectra (Figure \ref{fig:spectra}). The norm of \texttt{\texttt{apec}} means $10^{-14} (4 \pi)^{-1} [D_{\mathrm{A}} (1+z)]^{-2} \int n_{\mathrm{e}} n_{\mathrm{H}} dV$, where $D_{\mathrm{A}}$ is the angular diameter distance to the source, $z$ is the redshift, $n_{\mathrm{e}}$ and $n_{\mathrm{H}}$ are the electron and hydrogen densities, and $dV$ is the volume element. The norm of \texttt{gaussian} and \texttt{feklor} is total photons s$^{-1}$ cm$^{-2}$ in the line, respectively.} 
\label{tab:best-fit_feklor}
\centering
\begin{tabular}{ccccr}
\hline 
Instrument & Energy Band & Component & Parameter & Best-fit Value \\ \hline
\multirow{8}{*}{Xtend} & \multirow{8}{*}{1$-$9 keV} & \texttt{tbabs} & $N_{\mathrm{H}}$ ($10^{22}$ cm$^{-2}$) & $7.03^{+1.01}_{-1.03}$ \\ \cline{3-5} 
& & \multirow{3}{*}{\texttt{apec}} & $kT$ (keV) & $3.16^{+0.80}_{-0.50}$ \\ 
& & & $Z$ ($Z_{\odot}$) & $0.37^{+0.15}_{-0.22}$ \\ 
& & & norm ($10^{-3}$)& $1.98^{+0.63}_{-0.50}$ \\ \cline{3-5}
& & \multirow{3}{*}{\texttt{gauss}} & $E_{l}$ (keV) & $6.58^{+0.07}_{-0.08}$ \\ 
& & & $\sigma$ (keV) & $0$ (fixed) \\
& & & norm ($10^{-6}$) & $2.09^{+2.67}_{-1.35}$ \\ \cline{3-5}
& & \multicolumn{2}{c}{$C$ (d.o.f)} & 1407 (1326) \\ \hline
\multirow{20}{*}{Resolve} & \multirow{4}{*}{6.50$-$6.72 keV} & \multirow{3}{*}{\texttt{apec}} & $kT$ (keV) & $2.50^{+1.34}_{-0.61}$ \\
& & & $Z$ ($Z_{\odot}$) & $0.17^{+0.12}_{-0.07}$ \\
& & & norm ($10^{-3}$) & $7.70^{+8.11}_{-3.98}$ \\ \cline{3-5}
& & \multicolumn{2}{c}{$PG$ (d.o.f)} & 103 (101) \\ \cline{2-5}
& \multirow{5}{*}{6.36$-$6.43 keV ($H_{0}$)} & \multirow{3}{*}{\texttt{apec}} & $kT$ (keV) & $2.50$ (fixed) \\
& & & $Z$ ($Z_{\odot}$) & $0.17$ (fixed) \\
& & & norm ($10^{-3}$) & $7.70$ (fixed) \\ \cline{3-5}
& & \texttt{feklor} ($q=0$) &  norm ($10^{-6}$) & $0.90^{+0.57}_{-0.46}$ \\ \cline{3-5}
& & \multicolumn{2}{c}{$PG$ (d.o.f)} & 108 (139) \\ \cline{2-5}
& \multirow{11}{*}{6.36$-$6.43 keV ($H_{\mathrm{ex}}$)} & \multirow{3}{*}{\texttt{apec}} & $kT$ (keV) & $2.50$ (fixed) \\
& & & $Z$ ($Z_{\odot}$) & $0.17$ (fixed) \\
& & & norm ($10^{-3}$) & $7.70$ (fixed) \\ \cline{3-5}
& & \texttt{feklor} ($q=0$) &  norm ($10^{-6}$) & $0.59^{+0.53}_{-0.42}$ \\ \cline{3-5}
& & \multirow{3}{*}{\texttt{gauss} (additional K$\alpha_{1}$ component)} & $E_{l}$ (keV) & $6.398^{+0.002}_{-0.002}$ ($=E_{\mathrm{ex}}$) \\
& & & $\sigma$ (keV) & $0$ (fixed) \\
& & & norm ($10^{-6}$) & $0.32^{+0.31}_{-0.22}$ ($=A_{\mathrm{ex}}$) \\ \cline{3-5}
& & \multirow{3}{*}{\texttt{gauss} (additional K$\alpha_{2}$ component)} & $E_{l}$ (keV) & $6.385$ ($=E_{\mathrm{ex}}-0.013$) \\
& & & $\sigma$ (keV) & $0$ (fixed) \\
& & & norm ($10^{-6}$) & $0.16$ ($=0.51A_{\mathrm{ex}}$) \\ \cline{3-5}
& & \multicolumn{2}{c}{$PG$ (d.o.f)} & 102 (137) \\ \hline
\end{tabular}
\end{table*}

\subsection{Data Reduction}\label{subsec:data_reduction}
We downloaded the Rev. 3 data from ISAS/JAXA's DARTS\footnote{\url{https://darts.isas.jaxa.jp}} and reprocessed them using HEASoft version 6.36 and the 20260315 version of calibration database (CALDB).

\subsubsection{Xtend}
Figure \ref{fig:obs_overview}a shows the Xtend RGB image of the L1688 dark cloud in the $\rho$ Ophiuchi star-forming region.
Xtend events obtained before the time system transition from SMU to GPS were flagged as \texttt{bad} status and normally removed with the standard screening criteria.
However, after consultation with the XRISM Science Operations Team (SOT), we generated a revised GTI file by supplementing the original Xtend GTI file (\texttt{xa201047010xtd\_tel.gti}) with the missing time intervals from \texttt{xa201047010\_tel.gti} using the \texttt{mgtime} command, allowing us to retain the events obtained during this period.
We then reran \texttt{xtdpipeline} and reprocessed the data so that the cleaned event file covered the full observing period.
The effective exposure of the cleaned event file obtained through this reprocessing was 111 ks.
Even when the GPS was not synchronized, the timing accuracy satisfied the mission requirement, 350 $\mu$s \citep{Shidatsu_2025}.

After the reprocessing described above, we extracted the light curves and spectral files of Elias 29 from a circular region with a radius of 1 arcmin with \texttt{xselect} using all available exposure time.
We generated the response matrix, exposure map, and ancillary response file with the \texttt{xtdrmf}, \texttt{xaexpmap}, and \texttt{xaarfgen} commands, respectively.

\subsubsection{Resolve}\label{subsec:Resolve}
Figure~\ref{fig:obs_overview}b shows the Resolve field of view overlaid on the Xtend RGB image. 
We extracted the light curve and spectrum from 30 pixels in the array, excluding pixels 3--6, 12, and 27, and used only high-primary (Hp) grade events after the standard Resolve event screening based on the pulse rise time and pixel-to-pixel coincidence \citep{Mochizuki_2025}. 
The effective exposure after the screening was 106 ks.
Pixels 3--6 were excluded because they were contaminated by emission from WL~20 \citep{Wilking_1983}, another Class~I protostar located approximately 2~arcmin from Elias~29 (Figure~\ref{fig:obs_overview}b). Pixel~12 is a calibration pixel, while pixel~27 exhibits gain-variation characteristics that differ significantly from those of the other pixels.

The response matrix file and ancillary response file were generated using the \texttt{rslmkrmf} and \texttt{xaarfgen} commands, respectively. We adopted the X (extra-large) response matrix file in this study. We also generated the non-X-ray background (NXB) spectrum using the \texttt{rslnxbgen} command and NXB database (NXBDB) version~3, which covers the period from 2023 December 25 to 2026 January 31 and includes the Elias~29 observation period.
\texttt{rslnxbgen} estimates the NXB spectrum for a given observation using accumulated night-Earth data \citep{Mochizuki_2025}.
The count-rate spectra extracted in separate geomagnetic cutoff rigidity bins are combined with weights determined by the fraction of the science exposure spent in each bin.
The resulting weighted spectrum therefore does not follow simple Poisson counting statistics.

The absolute energy-scale calibration requirement of Resolve is $\pm2$~eV \citep{Eckart_2025}.
The gain-recovery report for this observation\footnote{\url{https://heasarc.gsfc.nasa.gov/FTP/xrism/postlaunch/gainreports/2/201047010_resolve_energy_scale_report.pdf}} shows an FWHM of $4.4581\pm0.0193$~eV and an energy shift of $-0.1793\pm0.0078$~eV for calibration pixel~12. For the remaining pixels, the corresponding values are $4.4898\pm0.0297$~eV and $0.0041\pm0.0124$~eV, respectively. 
Thus, the energy-scale offset for the pixels used in our spectral analysis is smaller than the mission requirement.

\begin{figure*}[t]
 \begin{center}
  \includegraphics[width=18cm]{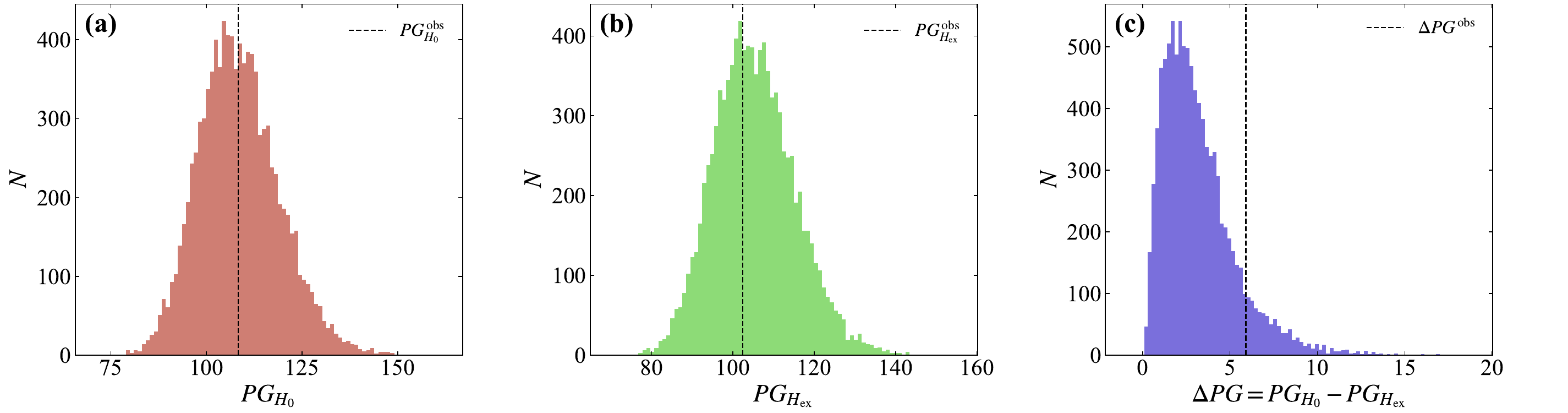}
  \caption{The distribution of (a) $PG_{H_0}$ (b) $PG_{H_\mathrm{ex}}$ , and (c) $\Delta PG = PG_{H_0} - PG_{H_\mathrm{ex}}$ of the $10^{4}$ mock samples produced by \texttt{fakeit} command in Xspec. Black dashed lines represent the observed values.
  \label{fig:statistics}}
 \end{center}
\end{figure*}

\section{Analysis and Results} \label{sec:analysis_result}
Figure \ref{fig:obs_overview}c shows the 2--10 keV light curves obtained by Resolve and Xtend.
During the three-day observation, the X-ray flux of Elias~29 varied by a factor of a few. In particular, an X-ray brightening event, likely a protostellar flare, was detected at $t=2.3$~days, where $t$ represents the elapsed time in days since MJD 60898 (2025 August 11 00:00 UT). 
The flare is estimated to have radiated an X-ray energy of $10^{34}$--$10^{35}$~erg, corresponding to a typical flare on pre-main-sequence stars that occurs at a rate of approximately $10^{2}$--$10^{3}$ events per year \citep{Getman_2021a}.
Due to the limited photon statistics, the spectral analysis presented below is based on spectra extracted over the entire observation, without separating the flare and quiescent intervals.

Figure \ref{fig:spectra}a and b show the Xtend wide-band (1--9 keV) and Resolve Fe-band (6.36--6.72 keV) spectra, respectively.
We first fitted the broadband Xtend spectrum using Cash statistic \citep{Cash_1979} with a model consisting of thermal bremsstrahlung emission (\texttt{apec}) from a collisional ionization equilibrium (CIE) plasma in the stellar corona, attenuated by absorption in the circumstellar disk and envelope (\texttt{tbabs}), together with fluorescent Fe K$\alpha$ line (\texttt{gauss}) from the circumstellar material (Figure \ref{fig:spectra}a).
The best-fit parameters of the hydrogen column density and temperature were $N_{\mathrm{H}}=7.03^{+1.01}_{-1.03}\times10^{22}$ cm$^{-2}$ and $kT=3.16^{+0.80}_{-0.50}$ keV, respectively (Table \ref{tab:best-fit_feklor}).
The best-fit centroid energy of the Gaussian component was $6.58^{+0.07}_{-0.08}$~keV, higher than the Fe K$\alpha$ energy range analyzed with Resolve below (6.36--6.43~keV).
This discrepancy results from the limited energy resolution of Xtend, which makes it difficult to separate the fluorescent Fe K$\alpha$ emission from the nearby Fe XXV He$\alpha$ emission complex.

Next, we analyzed the Resolve Fe-band spectrum using \texttt{pgstat} in Xspec, which treats the source-region counts as
Poisson distributed and the background estimate as having Gaussian errors. 
As described in Section \ref{subsec:Resolve}, the NXB spectrum generated by \texttt{rslnxbgen} is a weighted combination of night-Earth spectra from different geomagnetic cutoff rigidity bins and therefore does not follow simple Poisson counting statistics.
We then used \texttt{pgstat} since selecting \texttt{cstat} with a Poisson background spectrum invokes the W statistic, which assumes Poisson-distributed background counts.

We first fitted the Fe~XXV band at 6.50--6.72~keV with a CIE plasma model (\texttt{apec}) to determine the continuum shape and plasma temperature in the Fe K-shell energy band (Figure~\ref{fig:spectra}b). The best-fit temperature was $kT=2.50^{+1.34}_{-0.61}$~keV (Table \ref{tab:best-fit_feklor}), consistent with that obtained from the broadband Xtend spectrum within the statistical error. We then analyzed the Fe K$\alpha$ line with a thermal bremsstrahlung continuum, whose parameters are fixed to the values derived from the Fe~XXV-band fit described above.

We first fitted the Fe K$\alpha$ line with the \texttt{feklor} model in Xspec, which describes the neutral ($q=0$) Fe K$\alpha$ emission using seven Lorentzian components based on the laboratory measurements of \citet{Holzer_1997}.
We refer to this model as $H_0$.
The model accounts for the intrinsic fine structure and natural widths of the neutral Fe K$\alpha_{1}$ ($2p_{3/2} \rightarrow 1s$) and K$\alpha_{2}$ ($2p_{1/2} \rightarrow 1s$) lines, whose characteristic energies are $E_0 = 6.404$~keV and $E_0 - 0.013 = 6.391$~keV, respectively \citep{Holzer_1997, Deslattes_2003}.
Keplerian velocities of the disk below 50~km~s$^{-1}$ imply Doppler broadening of approximately 1~eV at 6.4~keV, smaller than the Resolve FWHM of 4.49~eV (Section~\ref{subsec:Resolve}), and were therefore neglected.
The normalization of \texttt{feklor}, $A_0$, was the only free parameter in $H_0$. 
As shown in Figure~\ref{fig:spectra}c, $H_0$ failed to reproduce the fine structure of the observed Fe K$\alpha$ emission around 6.398 and 6.385~keV. The observed spectrum appears to require two additional components redshifted by approximately 6~eV from the neutral K$\alpha_1$ and K$\alpha_2$ lines.

We then added an additional Fe K$\alpha$ doublet as two Gaussian components, with the K$\alpha_1$ energy $E_{\rm ex}$ and the K$\alpha_2$ energy fixed at $E_{\rm ex}-0.013~\mathrm{keV}$, adopting the same K$\alpha_2$/K$\alpha_1$ photon-flux ratio of 0.510 as for neutral Fe \citep{Scofield_1974, Holzer_1997, Palmeri_2003}. 
Given the limited photon statistics, the detailed intrinsic line profile of the additional component, including its fine structure and natural widths, cannot be constrained by the present data. Then, both Gaussian components were assumed to have zero intrinsic width and were folded through the instrumental response.
The K$\alpha_1$ normalization of the additional component, $A_{\rm ex}$, and its centroid energy, $E_{\rm ex}$, were allowed to vary together with $A_0$. 
We refer to this model as $H_{\mathrm{ex}}$.

Figure~\ref{fig:spectra}d shows the best-fitting $H_{\mathrm{ex}}$ model. The best-fitted centroid energy of the additional K$\alpha_1$ component was $E_{\rm ex}=6.398^{+0.002}_{-0.002}$~keV, corresponding to an energy shift relative to the neutral K$\alpha_1$ line of $\Delta E_{\mathrm{K}\alpha_1}=E_{\rm ex}-E_0=-6^{+2}_{-2}$~eV. 
The magnitude of this energy shift is substantially larger than the energy-scale offsets reported for this observation, $-0.1793 \pm 0.0078$~eV for the calibration pixel and $0.0041 \pm 0.0124$~eV for the remaining pixels (Section \ref{subsec:Resolve}). 
The equivalent widths (EWs) were calculated from the fitted line photon fluxes divided by the local photon flux density of the fixed \texttt{apec} model, using 6.40~keV for the neutral component and summing the values evaluated at the two Gaussian line energies for the additional doublet.
The summed EWs of the K$\alpha_1$ and K$\alpha_2$ lines were $32^{+29}_{-23}$~eV for the neutral component and $26^{+26}_{-19}$~eV for the additional component.

We assessed the statistical significance for an additional component in the
Fe K$\alpha$ profile using Monte Carlo simulations. 
The observed improvement in the fit statistic due to the additional doublet is calculated as,
\begin{equation}
\Delta PG^{\mathrm{obs}} = PG_{H_{0}}^{\mathrm{obs}} - PG_{H_\mathrm{ex}}^{\mathrm{obs}},
\label{eq:mc_delta_pg}
\end{equation}
where $PG_{H_0}^{\mathrm{obs}}$ and $PG_{H_\mathrm{ex}}^{\mathrm{obs}}$ are PG-statistic values under $H_0$ and $H_\mathrm{ex}$, respectively.
The spectral fits for the observed spectrum gave $PG_{H_{0}}^{\mathrm{obs}}=108.32$ and $PG_{H_\mathrm{ex}}^{\mathrm{obs}}=102.41$, yielding $\Delta PG^{\mathrm{obs}}=5.91$. 
We generated $N=10^{4}$ mock spectra using the \texttt{fakeit} command in Xspec, with statistical fluctuations enabled. The simulations used the best-fitting $H_0$ model for the observed spectrum and the actual exposure time of 106~ks. Each mock spectrum was then fitted with both $H_0$ and $H_\mathrm{ex}$. To reduce sensitivity to the initial line energy when fitting $H_\mathrm{ex}$, we first scanned $E_{\rm \mathrm{ex}}$ over 6.38--6.42~keV on a uniform grid that included both endpoints, with a spacing no greater than 0.5~eV. At each grid point, $E_{\rm \mathrm{ex}}$ was held fixed while both $A_{0}$ and $A_{\rm ex}$ were optimized. We then refined the fits by allowing $E_{\rm \mathrm{ex}}$ and both normalizations to vary, starting from every local minimum of the grid profile and both endpoints of the search interval. We adopted the lowest PG-statistic value as $PG_{H_\mathrm{ex}}$ among the grid fits, refined fits, and null-model solution.

\begin{deluxetable*}{ccccccc}
\tablecaption{Comparison of parameters estimated from X-ray continuum of Elias~29
\label{tab:previous_xray}}
\tablehead{
\colhead{Instrument (year)} &
\colhead{Time Selection} &
\colhead{$N_{\mathrm H}$} &
\colhead{$kT$} &
\colhead{$L_{\mathrm X}$} &
\colhead{$L_{\mathrm X}$ band} &
\colhead{Ref.} \\
\colhead{} & \colhead{} &
\colhead{$(10^{22}~\mathrm{cm^{-2}})$} &
\colhead{(keV)} &
\colhead{$(10^{30}~\mathrm{erg~s^{-1}})$} &
\colhead{(keV)} & \colhead{}
}
\startdata
Chandra/ACIS-I (2000) & Quiescent &
$7.6^{+0.9}_{-0.8}$ &
$4.3^{+1.7}_{-1.1}$ & $1.4$ & $0.5$--$10$ & (1) \\
Chandra/ACIS-I (2000) & Flare &
$7.6^{+0.9}_{-0.8}$ &
$7.5^{+8.7}_{-2.6}$ & $3.5$ & $0.5$--$10$ & (1) \\
XMM--Newton/EPIC (2001) & Observation-averaged &
$4.8^{+0.3}_{-0.3}$ & $4.3^{+0.5}_{-0.5}$ & \nodata & \nodata & (2) \\
XMM--Newton/PN (2005) & Quiescent (seg 3$-$5) &
$6.4^{+0.3}_{-0.3}$ & $3.9^{+0.3}_{-0.3}$ & \nodata & \nodata & (3) \\
NuSTAR (2015) & Flare &
$7.6$ (fixed) & $3.2^{+1.3}_{-0.8}$ &
\nodata & \nodata & (4) \\
XMM--Newton/PN (2017) & Quiescent &
$5.8^{+0.6}_{-0.5}$ & $4.2^{+1.1}_{-0.6}$ &
$1.4$ & $0.3$--$8$ & (5) \\
XRISM/Xtend (2025) & Observation-averaged &
$7.03^{+1.01}_{-1.03}$ & $3.16^{+0.80}_{-0.50}$ &
$6.0$ & $0.3$--$10$ & (6)
\enddata

\tablecomments{
Uncertainties are at 90\% confidence for references (1), (4), (5),
and this work, and at $1\sigma$ for reference (3).
Errors for reference (2) are reproduced as reported because the
confidence level is not explicitly specified in the source consulted.
The luminosities are absorption-corrected and rescaled to 137~pc
from 165~pc for reference (1) and 120~pc for reference (5).
}

\tablerefs{
(1) \citet{Imanishi_2001},
(2) \citet{Favata_2005},
(3) \citet{Giardino_2007},
(4) \citet{Vievering_2019},
(5) \citet{Pillitteri_2019},
(6) This work.
}
\end{deluxetable*}
\begin{deluxetable*}{ccrrc}
\tablecaption{Comparison of Fe K$\alpha$ parameters of Elias~29
\label{tab:previous_feka}}
\tablehead{
\colhead{Instrument (year)} &
\colhead{Time Selection} &
\colhead{Line energy} &
\colhead{EW} &
\colhead{Ref.} \\
\colhead{} & \colhead{} &
\colhead{(keV)} &
\colhead{(eV)} & \colhead{}
}
\startdata
Chandra/ACIS-I (2000) & Observation-averaged &
$6.45^{+0.05}_{-0.05}$ & $150$ & (2) \\
XMM--Newton/EPIC (2001) & Observation-averaged &
$6.43^{+0.04}_{-0.04}$ & $120$ & (2) \\
XMM--Newton/PN (2005) & Flare &
$6.40$ (fixed) & $60$ & (3) \\
XMM--Newton/PN (2005) & Quiescent (seg 3$-$5) &
$6.40$ (fixed) & $147$ & (3) \\
NuSTAR (2015) & Flare &
$6.40$ (fixed) & $120$ & (4) \\
XMM--Newton/EPIC (2017) & Quiescent (First/all) &
$6.42^{+0.06}_{-0.04}$ &
$150^{+50}_{-50}$ & (5) \\
XMM--Newton/EPIC (2017) & Preflare (Second/seg 1) &
$6.53^{+0.08}_{-0.10}$ &
$470^{+330}_{-220}$ & (5) \\
XMM--Newton/EPIC (2017) & Flare peak (Second/seg 2) &
$6.51^{+0.19}_{-0.11}$ &
$210^{+190}_{-110}$ & (5) \\
XMM--Newton/EPIC (2017) & Flare decay (Second/seg 3) &
$6.40^{+0.03}_{-0.03}$ &
$410^{+90}_{-80}$ & (5) \\
\multirow{2}{*}{XRISM/Resolve (2025)} &
\multirow{2}{*}{Observation-averaged} &
$6.404$ (fixed) &
$32^{+29}_{-23}$ & (6) \\
& &
$6.398^{+0.002}_{-0.002}$ &
$26^{+26}_{-19}$ & (6) 
\enddata


\tablecomments{
Errors are at $1\sigma$ for reference (3) and 90\% confidence
for reference (4), (5) and this work.
Reference (2) errors are reproduced as reported,
without assuming a confidence level.
}

\tablerefs{
(2) \citet{Favata_2005},
(3) \citet{Giardino_2007},
(4) \citet{Vievering_2019},
(5) \citet{Pillitteri_2019},
(6) This work.
}
\end{deluxetable*}

Figure \ref{fig:statistics} shows the distribution of the PG-statistic values for the mock samples.
We estimated the null tail probability using the finite-simulation
correction
\begin{equation}
  p_{\rm MC}=\frac{k+1}{N+1},
  \label{eq:mc_pvalue}
\end{equation}
where $k$ is the number of realizations satisfying $\Delta PG \geq \Delta PG^{\mathrm{obs}}$.
Of the $N=10^{4}$ realizations, $k=1005$ produced an improvement at least as large as observed (Figure \ref{fig:statistics}c), which gave $p_{\rm MC}=0.10$.
This means that the Monte Carlo simulations yield a false-alarm probability of approximately 10\% for the additional component under the null hypothesis.

\section{Discussion} \label{sec:discussion}
\subsection{Comparison with Previous X-ray Observations}
\label{subsec:previous_xray}
Table~\ref{tab:previous_xray} summarizes the X-ray properties of
Elias~29 reported in previous observations and compares them
with our XRISM results.
The column density measured with Xtend,
$N_{\mathrm{H}}=7.03^{+1.01}_{-1.03}\times10^{22}$~cm$^{-2}$,
is within the range of previously reported values.
Our broadband temperature of
$kT=3.16^{+0.80}_{-0.50}$~keV is also broadly comparable
to the few-keV temperatures found in earlier observations.
The reported X-ray luminosities are of the same order of magnitude as that measured in our observation, although the energy bands adopted in previous studies differ somewhat.
The solar X-ray luminosity is known to vary by approximately an order of magnitude over its roughly 11-year activity cycle \citep[e.g.,][]{Peres_2000}.
Multi-epoch X-ray studies have also investigated long-term
variability in young stellar objects
\citep[e.g.,][]{Getman_2024, Schulz_2024, Silverberg_2025}.
For Elias~29, the available observations over the past two decades
show no comparably large luminosity differences among the sampled
epochs, although their sparse temporal coverage does not allow
a firm assessment of possible activity cycles.
Cross-calibration uncertainties in the effective areas of X-ray instruments, typically at the 10--20\% level \citep[][]{Tsujimoto_2011, Madsen_2017, Inoue_2026c}, may also contribute to the differences among the reported luminosities.

Previous observations have already established that Fe K$\alpha$ emission can persist outside obvious flares (Table~\ref{tab:previous_feka}).
\citet{Pillitteri_2019} reported Fe K$\alpha$ complex EWs of 150--470~eV and tentative variability in the line centroid.
For comparison, the sum of the two components in our observation-averaged best-fitting model has an EW of approximately 58~eV.
Although this best-fit value is smaller than those reported previously, differences in time selection and spectral modeling, together with the statistical uncertainties, complicate comparisons between epochs since the present photon statistics do not permit comparable time-resolved measurements.

The large EWs reported previously are difficult to reproduce with simple disk-irradiation models.
EWs much above $\sim100$--$150$~eV are difficult to obtain in flat-disk models with approximately solar Fe abundance and a directly visible illuminating source, although the predicted values depend on the illuminating spectrum and geometry \citep{Giardino_2007,Drake_2008}.
Larger observed EWs can result from preferential obscuration of the direct continuum or a larger solid angle subtended by the reprocessing material \citep{Drake_2008}.
An additional contribution from collisional excitation by highly energetic particles also been proposed \citep{Giardino_2007,Pillitteri_2019}.

\subsection{Origin of the redshift component}
As described in Section \ref{sec:analysis_result}, the fluorescent Fe K$\alpha$ emission shows a marginal preference for an unshifted neutral component and an additional component redshifted by $-6^{+2}_{-2}$~eV. The statistical significance of the additional redshifted component is 90\%.
The magnitude of this energy shift is larger than the systematic energy offsets associated with the Resolve energy calibration (Section \ref{subsec:Resolve}).
In this section, we discuss possible origins of the redshifted component.

\subsubsection{Motions of XRISM, Earth, and Elias~29}
There are three possible contributions to the Doppler shift arising from the relative motions of XRISM, Earth, and Elias~29.
\begin{enumerate}
    \item The absolute value of the orbital velocity of XRISM projected along the line of sight toward Elias~29 is bounded by the orbital speed,
\begin{equation}
v=\frac{2\pi(R_{\oplus}+h)}{P}=7.6~\mathrm{km~s^{-1}},
\end{equation}
where $R_{\oplus}=6370$~km is the radius of the Earth, $h=575$~km is the orbital altitude of XRISM, and $P=96$~min is the orbital period of XRISM \citep{Tashiro_2025}.
    \item The systemic velocity of Elias~29 is 4~km~s$^{-1}$ \citep{Oya_2019}.
    \item The Earth's orbital velocity projected along the line of sight toward Elias~29 during the observation is approximately 27~km~s$^{-1}$.
\end{enumerate}
Even when these contributions are combined, the total velocity is less than 40~km~s$^{-1}$, which is insufficient to explain the observed energy shift of $-6^{+2}_{-2}$~eV, corresponding to a velocity of $280^{+90}_{-90}$~km~s$^{-1}$. Furthermore, these velocity components would produce a systematic shift of the entire Fe K$\alpha$ line rather than two distinct unshifted and redshifted components. Therefore, the observed spectral structure cannot be explained by these Doppler shifts.

\subsubsection{Bulk motion of jet material}
We consider an interpretation in which the observed redshift of the Fe K$\alpha$ emission arises from the bulk motion of jet material.
In this scenario, the Fe K$\alpha$ emission could originate from jet material moving along the line of sight and irradiated by X-rays from the central protostar.
ALMA observations revealed shocked molecular gas in Elias~29 with a line-of-sight velocity of 4.3~km~s$^{-1}$, which \citet{Oya_2025} interpreted as evidence for a jet-driven bow shock.
Even after correcting for projection, the inferred velocity is only 24.8~km~s$^{-1}$, which is approximately an order of magnitude smaller than the observed redshift.
On the other hand, recent James Webb Space Telescope (JWST) observations of other embedded protostars have revealed high-velocity jets traced by Fe$^{+1}$ emission, with velocities of 147--184~km~s$^{-1}$ after correcting for inclination \citep{Federman_2026}.
They suggest that a faster jet component not traced by the ALMA observations could potentially contribute to the redshifted Fe K$\alpha$ emission in Elias~29.

At present, the jet interpretation addresses the possible origin of the energy shift.
We cannot constrain the fluorescent line emission from irradiated jet material, which depends on its column density, Fe abundance, covering factor, and illumination geometry.
Its contribution to the line strength therefore remains unquantified, and a model incorporating jet emission would also need to account for the total Fe K$\alpha$ EW and its variability.
Future JWST observations could provide important constraints on the jet velocity and geometry, helping to test this possibility.

\subsubsection{Ionization-induced redshift}
\begin{figure}[t]
 \begin{center}
  \includegraphics[width=0.45\textwidth]{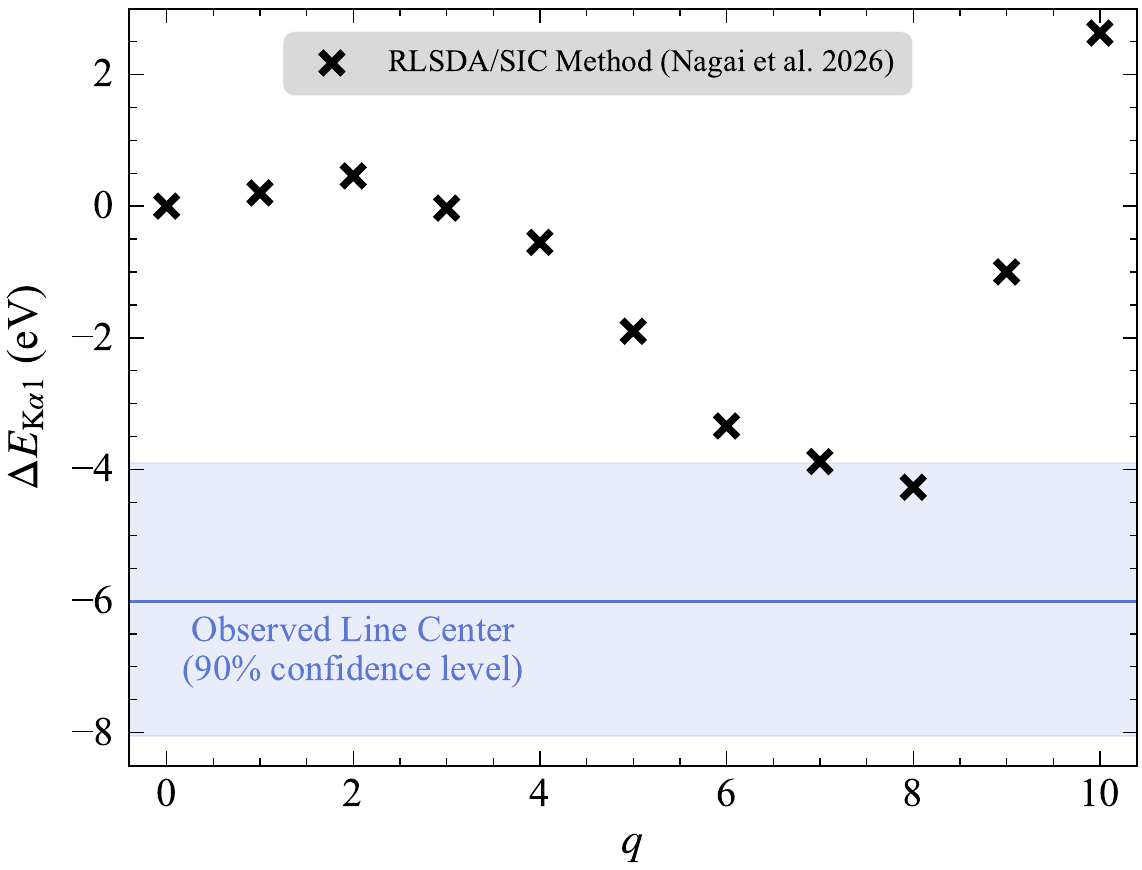}
  \caption{Energy shift of the Fe K$\alpha_{1}$ line as a function of the ionization degree, $q$. The black crosses show the RLSDA/SIC calculations \citep{Perdew_1981, Nagai_2026}, and the blue-shaded region indicates the 90\% confidence interval of $E_{\mathrm{ex}}-E_{0}$.
  \label{fig:energy_shift}}
 \end{center}
\end{figure}

 Another possible interpretation is an ionization-induced redshift caused by changes in the electronic structure \citep{Nagai_2026}. Figure~\ref{fig:energy_shift} shows the shift of the Fe K$\alpha_{1}$ line as a function of the ionization degree, $q$, measured relative to the line centroid at $q=0$. 
 The largest predicted redshifts occur near $q=7$--$8$ and are approximately 4~eV. These predictions are compatible with the fitted shift of $-6^{+2}_{-2}$~eV near the edge of its 90\% confidence interval, so the identification with these charge states remains tentative.
 The $\sim13$~eV energy separation between the K$\alpha_{1}$ and K$\alpha_{2}$ lines remains nearly unchanged from neutral to low-ionized Fe \citep{Kallman_2004}. In contrast, the K$\alpha_{2}$/K$\alpha_{1}$ flux ratio depends weakly on the ionization degree. If the observed redshift is attributed to ionization and the additional component originates from $q=7$--$8$ ions, a flux ratio of $\sim 0.6$ \citep{Palmeri_2003} would be more appropriate than the neutral value of 0.510 adopted in our baseline fit. However, this dependence is negligible given the present photon statistics. Indeed, fixing the flux ratio of the additional component to 0.6 improved the PG statistic by only 0.23, indicating that the present data provide little discrimination between these two prescriptions.


Fluorescent emission from a range of Fe charge states could contribute to the observed line profile \citep{Kallman_2004}.
The centroid and shape of such a blend depend on the transition energies, relative line emissivities, and line-of-sight velocities of the contributing material.
The two-component model should therefore be regarded as a phenomenological description of the profile, and the fitted centroid does not uniquely determine the underlying charge-state distribution.

\subsection{Radiative Transfer Calculations}
To investigate the spatial distribution of Fe ion fractions within the disk and envelope and assess whether ionization could explain the tentative redshift of the Fe K$\alpha$ emission, we calculated the photoionization equilibrium using Cloudy v25.0.0 \citep{Ferland_1998, Ferland_2017, Gunasekera_2025}, a one-dimensional, static, two-stream numerical radiative-transfer code.
The calculations include multiple Auger ionization following
inner-shell photoionization, based on electron yields from  \citet{Kaastra_1993}.
This process allows a single X-ray absorption event to produce highly charged Fe ions \citep{Adamkovics_2011}.

\subsubsection{Setup}\label{subsubsec:setup}
For the spectral energy distribution (SED) of the irradiating source, we adopted the best-fit model to the broadband Xtend spectrum, corresponding to a CIE plasma with $kT=3.16$~keV. The source luminosity was derived from the absorption-corrected 0.3--10~keV flux measured with Xtend, $F_{\mathrm{X}}=2.7 \times 10^{-12}$~erg~s$^{-1}$~cm$^{-2}$, which gives $L_{\mathrm{X}}=6.0 \times 10^{30}$~erg~s$^{-1}$.
To explore an approximate upper-limit case for gas-phase Fe ionization, we neglected dust grains in these calculations. The results of calculations including Inter Stellar Medium (ISM) like dust grains are presented in Appendix~\ref{sec:dust}.

For the density distribution of the disk and envelope, we adopted the axisymmetric disk and envelope model of
\citet{Rocha_2015}.
We used spherical coordinates $(r,\theta,\phi)$ centered on the protostar,
where $\theta$ is measured from the symmetry axis of the disk.
The disk mass density was described as
\begin{equation}
\begin{aligned}
\rho_{\mathrm{d}}(r,\theta)
&=
\frac{\Sigma_{0}}{\sqrt{2\pi}H(r)}
\left(\frac{r}{R_{\mathrm{d,out}}}\right)^{-1}
\\
&\quad\times
\exp\left[
-\frac{1}{2}
\left(\frac{r\cos\theta}{H(r)}\right)^{2}
\right],
\end{aligned}
\label{eq:disk_mass_density}
\end{equation}
where $\Sigma_{0}$ is the surface density at the outer disk radius.
The scale height was given by
\begin{equation}
H(r)
=
r
\left(\frac{H_{0}}{R_{\mathrm{d,out}}}\right)
\left(\frac{r}{R_{\mathrm{d,out}}}\right)^{2/7},
\label{eq:disk_scale_height}
\end{equation}
with $H_{0}/R_{\mathrm{d,out}}=0.17$ \citep{Lommen_2008, Miotello_2014, Rocha_2015}.
We adopted an inner disk radius of
$R_{\mathrm{d,in}}=0.36\ \mathrm{au}$ and an outer disk radius of
$R_{\mathrm{d,out}}=200\ \mathrm{au}$ \citep{Rocha_2015}.
The disk density was set to zero outside this radial range.

The normalization $\Sigma_{0}$ was determined by requiring the volume
integral of Equation~(\ref{eq:disk_mass_density}) to reproduce the disk
mass of $M_{\mathrm{d}}=0.003\,M_{\odot}$ adopted by
\citet{Rocha_2015}.
Specifically, we evaluated
\begin{equation}
\begin{aligned}
M_{\mathrm{d}}
&= \int \rho_{\mathrm{d}}(r,\theta)\,dV
\\
&= 2\pi
\int_{R_{\mathrm{d,in}}}^{R_{\mathrm{d,out}}}
\int_{0}^{\pi}
\rho_{\mathrm{d}}(r,\theta)
r^{2}\sin\theta
\,d\theta\,dr.
\end{aligned}
\label{eq:disk_mass_integral}
\end{equation}
This yields
\begin{equation}
\Sigma_{0}
=
1.06\times10^{-1}\ \mathrm{g\ cm^{-2}}.
\label{eq:sigma0}
\end{equation}

The envelope mass density was described by the radial power-law profile
\begin{equation}
\rho_{\mathrm{env}}(r,\theta)
=
\rho_{0}
\left(
\frac{R_{\mathrm{env,out}}}{r}
\right)^{3/2}
C(\theta),
\label{eq:envelope_mass_density}
\end{equation}
where $\rho_{0}$ is the density at the outer envelope radius and
$C(\theta)$ represents the bipolar cavity,
\begin{equation}
C(\theta)
=
\begin{cases}
0,
&
0\leq\theta<\theta_{\mathrm{c}}
\ \mathrm{or}\
\pi-\theta_{\mathrm{c}}<\theta\leq\pi,
\\
1,
&
\theta_{\mathrm{c}}\leq\theta\leq\pi-\theta_{\mathrm{c}}.
\end{cases}
\label{eq:cavity_function}
\end{equation}
We adopted a cavity half-opening angle of
$\theta_{\mathrm{c}}=30^{\circ}$,
an inner envelope radius of
$R_{\mathrm{env,in}}=0.36\ \mathrm{au}$,
and an outer envelope radius of
$R_{\mathrm{env,out}}=6000\ \mathrm{au}$ \citep{Rocha_2015}.
Throughout this paper, we define the envelope as the region where
the envelope density $\rho_{\mathrm{env}}$ (Equation~\ref{eq:envelope_mass_density})
exceeds the disk density $\rho_{\mathrm{d}}$ (Equation~\ref{eq:disk_mass_density}).

The normalization $\rho_{0}$ was determined from
\begin{equation}
\begin{aligned}
M_{\mathrm{env}}
&= \int \rho_{\mathrm{env}}(r,\theta)\,dV
\\
&= 2\pi
\int_{R_{\mathrm{env,in}}}^{R_{\mathrm{env,out}}}
\int_{0}^{\pi}
\rho_{\mathrm{env}}(r,\theta)
r^{2}\sin\theta
\,d\theta\,dr,
\end{aligned}
\label{eq:envelope_mass_integral}
\end{equation}
where the density inside the bipolar cavity was excluded from the mass
integral.
Using the envelope mass
$M_{\mathrm{env}}=0.028\,M_{\odot}$ adopted by
\citet{Rocha_2015}, we obtained
\begin{equation}
\rho_{0}
=
1.06\times10^{-20}\ \mathrm{g\ cm^{-3}}.
\label{eq:rho0}
\end{equation}

We converted the disk and envelope mass densities into hydrogen-nuclei
number densities according to
\begin{equation}
n_{\mathrm{H},k}^{(0)}(r,\theta)
=
\frac{\rho_{k}(r,\theta)}
{\mu_{\mathrm{H}}m_{\mathrm{H}}},
\qquad
k\in\{\mathrm{d},\mathrm{env}\},
\label{eq:number_density_conversion}
\end{equation}
where $m_{\mathrm{H}}$ is the hydrogen mass and
$\mu_{\mathrm{H}}$ is the mean mass per hydrogen nucleus in units of
$m_{\mathrm{H}}$.
We used $\mu_{\mathrm{H}}=1$ in the numerical calculation.

\begin{figure}[t]
 \begin{center}
  \includegraphics[width=0.45\textwidth]{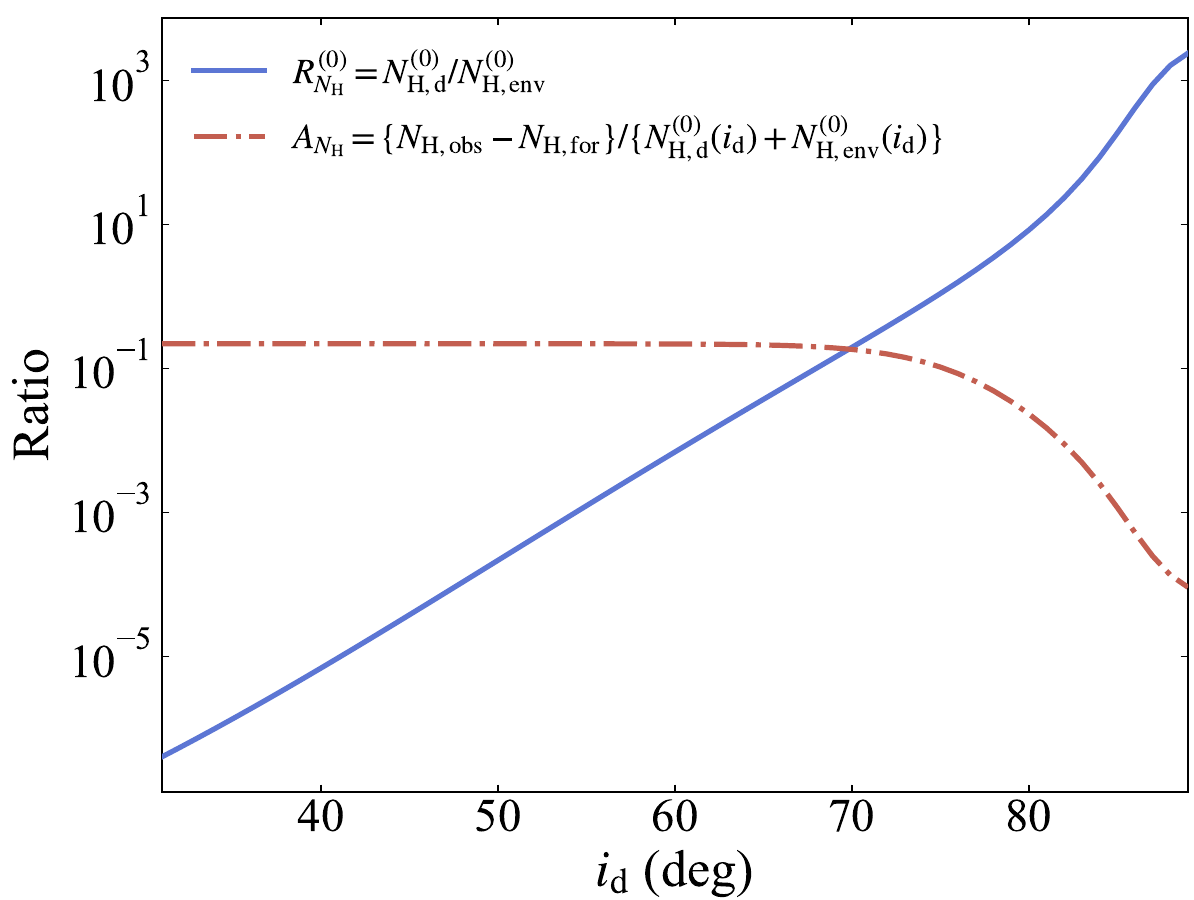}
  \caption{$R_{N_{\mathrm{H}}}^{(0)}$ and $A_{N_{\mathrm{H}}}$ as a function of the inclination angle of the disk $i_{\mathrm{d}}$.
  \label{fig:inclination_vs_density_factor}}
 \end{center}
\end{figure}

Since the X-ray source is located at the center of the system, the disk and envelope column densities before normalization were calculated as
\begin{equation}
\begin{aligned}
N_{\mathrm{H},k}^{(0)}(i_{\mathrm{d}})
&=
\int_{R_{k,\mathrm{in}}}^{R_{k,\mathrm{out}}}
n_{\mathrm{H},k}^{(0)}(r,i_{\mathrm{d}})\,dr
\\
&=
\int_{R_{k,\mathrm{in}}}^{R_{k,\mathrm{out}}}
\frac{\rho_{k}(r,\theta=i_{\mathrm{d}})}
{\mu_{\mathrm{H}}m_{\mathrm{H}}}\,dr,
\quad k\in\{\mathrm{d},\mathrm{env}\}.
\end{aligned}
\label{eq:model_column_density}
\end{equation}
Figure \ref{fig:inclination_vs_density_factor} shows the hydrogen column density ratio $R_{N_{\mathrm{H}}} = N_{\mathrm{H},\mathrm{d}}^{(0)}(i_{\mathrm{d}}) / N_{\mathrm{H},\mathrm{env}}^{(0)}(i_{\mathrm{d}})$.
As the disk approaches an edge-on configuration ($i_{\mathrm{d}}=90^{\circ}$), its contribution to the hydrogen column density along the line of sight becomes larger.

\begin{figure*}[]
 \begin{center}
  \includegraphics[width=18cm]{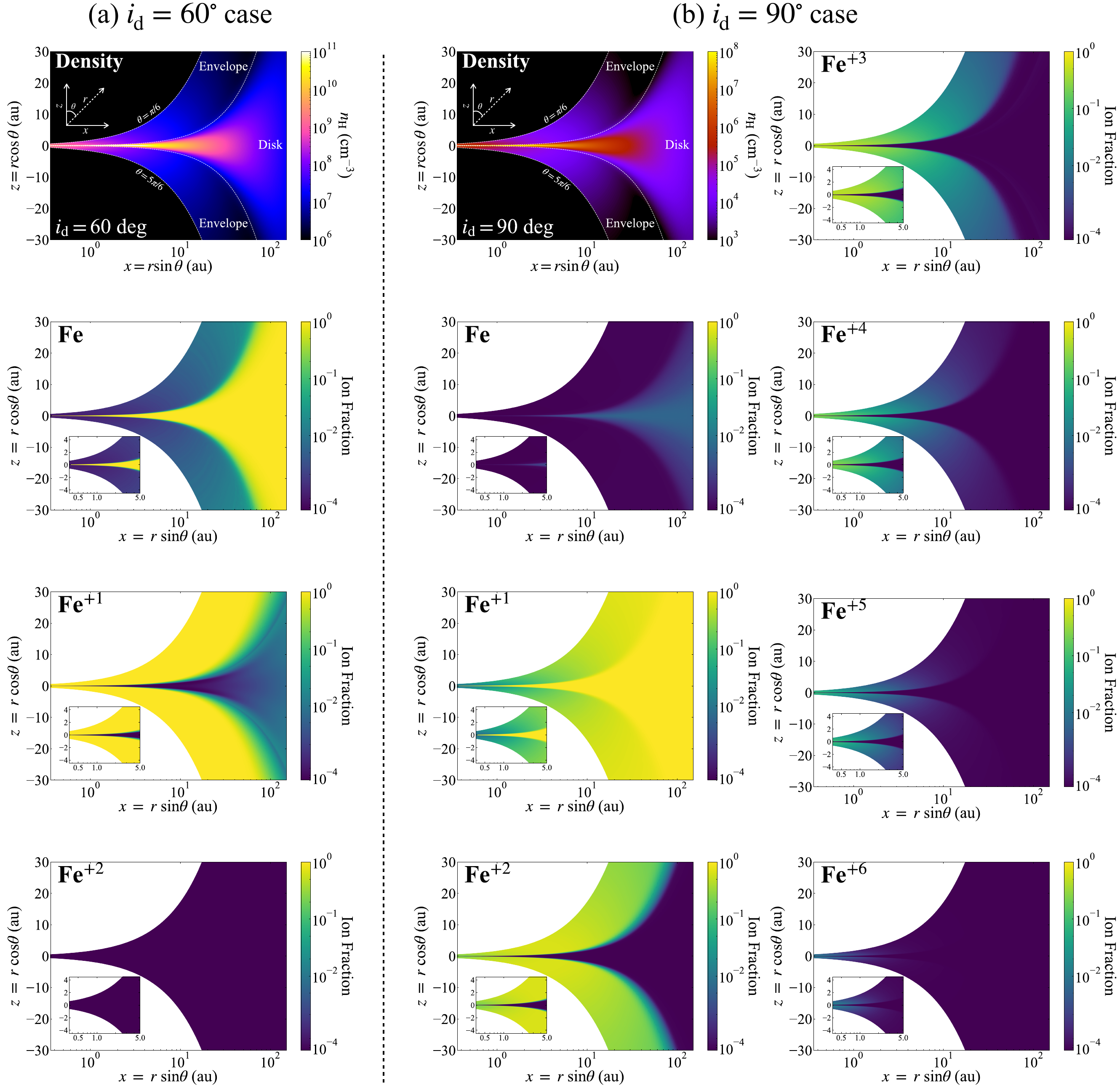}
  \caption{Density and Fe ion-fraction distributions calculated with Cloudy assuming a dust-free model, viewed edge-on, for (a) $i_{\mathrm{d}}=60^{\circ}$ and (b) $i_{\mathrm{d}}=90^{\circ}$ cases. Note that the density color-bar scales differ between the two cases. The inset panels show enlarged views of the Fe ion-fraction distributions near the inner edges of the disk and envelope.
  \label{fig:RT_results}}
 \end{center}
\end{figure*}

We scaled the overall density normalization so that the hydrogen column density integrated along the line of sight through the disk and envelope matched the circumstellar column density obtained by subtracting the foreground-cloud column density, $N_{\mathrm{H,for}} = 2N_{\mathrm{H_2,for}} = 3.8\times10^{22}$~cm$^{-2}$ \citep{Boogert_2002}, from the total column density inferred from the soft X-ray absorption in the Xtend spectrum, $N_{\mathrm{H,obs}}=7.0\times10^{22}$~cm$^{-2}$.
The normalization factor was defined as
\begin{equation}
A_{N_{\mathrm{H}}} (i_{\mathrm{d}})
=
\frac{N_{\mathrm{H,obs}} - N_{\mathrm{H,for}}}
{N_{\mathrm{H},\mathrm{d}}^{(0)}(i_{\mathrm{d}}) + N_{\mathrm{H},\mathrm{env}}^{(0)}(i_{\mathrm{d}})}.
\label{eq:nh_normalization}
\end{equation}
As shown in Figure~\ref{fig:inclination_vs_density_factor}, $A_{N_{\mathrm{H}}}$ remains nearly constant for $i_{\mathrm{d}}<70^{\circ}$ and decreases monotonically at larger inclination angles. This behavior arises because, for $i_{\mathrm{d}}<70^{\circ}$, the spherically distributed envelope dominates the line-of-sight column density, whereas in the more edge-on configuration at $i_{\mathrm{d}}>70^{\circ}$, the disk becomes the dominant contributor to the line-of-sight column density.
The final number-density distributions were then defined as
\begin{equation}
n_{\mathrm{H}}(r,\theta)
=
A_{N_{\mathrm{H}}} n_{\mathrm{H},\mathrm{d}}^{(0)}(r,\theta) + A_{N_{\mathrm{H}}} n_{\mathrm{H},\mathrm{env}}^{(0)}(r,\theta).
\label{eq:normalized_number_density}
\end{equation}

We calculated the Fe ion fractions for $i_{\mathrm{d}}=60^\circ$ and $90^\circ$, considering previous estimates of the disk inclination angle (Section~\ref{subsec:Elias29}).
The calculations were performed along 1200 polar-angle directions ($30^\circ<\theta<90^\circ$) in the $x$--$z$ plane (Figure~\ref{fig:RT_results}), over $0.36<r<200$~au, with the outer boundary corresponding to the disk radius \citep{Rocha_2015}.
For the $i_{\mathrm{d}}=60^\circ$ case, the hydrogen number density near the inner edge of the disk midplane reaches $\sim10^{13}~\mathrm{cm^{-3}}$. When the gas temperature was determined self-consistently from thermal balance, the Cloudy calculations became numerically unstable and failed to converge in the dense disk midplane. We therefore prescribed the gas temperature using the radial temperature profile of the minimum-mass solar nebula model of \citet{Hayashi_1981},
\begin{equation}
T(r)=280\left(\frac{r}{1~\mathrm{au}}\right)^{-1/2}~\mathrm{K},
\end{equation}
instead of solving for the thermal balance. 
At the temperatures expected in the disk and envelope ($<10000$ K), collisional ionization of Fe is negligible compared with photoionization \citep[e.g.,][]{Kallman_2007}. Although the recombination rates retain some temperature dependence, the ionization balance in the relevant region is primarily controlled by photoionization. We therefore expect the assumed temperature profile to have only a minor effect on the derived Fe ionization fractions.
We also included the effects of galactic cosmic-ray ionization using the \texttt{cosmic rays background} command in Cloudy, based on the cosmic-ray ionization rate from \citet{Glassgold_1974, Indriolo_2007}.
The contribution of cosmic-ray ionization to the Fe ionization balance is presented in Appendix~\ref{sec:cosmic_ray}.

\subsubsection{Results}

Figure \ref{fig:RT_results} shows the density and ion fraction distribution in the disk and envelope for $i_{\mathrm{d}}=60^\circ$ and $90^\circ$ cases.
For $i_{\mathrm{d}}=60^\circ$, most of the disk is dominated by neutral Fe, while most of the envelope is ionized only up to Fe$^{+1}$. More highly ionized species with charge states of Fe$^{+2}$ or above are absent from both the disk and envelope. In contrast, for $i_{\mathrm{d}}=90^\circ$, photoionization is more effective. Fe$^{+1}$ becomes the dominant charge state over most of the disk, while the inner region of the envelope is ionized up to approximately Fe$^{+5}$.

Even in the $i_{\mathrm{d}}=90^\circ$ case, where the densities of the disk and envelope are minimized, X-ray photoionization produces Fe ions only up to approximately Fe$^{+5}$, and the $q=7$--$8$ ions suggested by the observations do not appear. 
Furthermore, the observed equivalent width of the Fe K$\alpha$ emission suggests that the disk of Elias~29 is inclined slightly away from a completely edge-on configuration (Appendix~\ref{sec:inclination}). 
These results indicate that ionization by X-ray photoionization and galactic cosmic-ray ionization may not be sufficient to explain the observed ionization state. 
However, our calculations treat each polar-angle direction independently and neglect X-ray photons scattered into the disk from other directions.
Since such scattering can enhance ionization in the disk interior \citep{Igea_1999, Bethell_2011}, this approximation may partly explain the discrepancy between the calculated and inferred Fe ionization states.

Ionization by stellar energetic particles, which is not included in the present Cloudy calculations, may also make a non-negligible contribution to the ionization of the disk and envelope. 
This possibility is consistent with previous studies suggesting that the large Fe K$\alpha$ EWs observed in Elias~29 may require an additional contribution from collisional ionization by energetic particles \citep{Giardino_2007,Pillitteri_2019}.
\citet{Rab_2017} and \citet{Brunn_2024} showed that ionization by stellar energetic particles can dominate in regions where the hydrogen column density measured along the particle propagation paths is below $10^{25}$~cm$^{-2}$. The detection of a stellar flare during the XRISM observation also supports a possible contribution from particle-driven ionization \citep{Kimura_2023}. 
Although the ionization state may have temporarily reached $q=7$--$8$ during the flare, the X-ray luminosity increased by only a factor of a few relative to the quiescent level, even at the flare peak (Figure \ref{fig:obs_overview}c), and such a modest increase in X-ray irradiation is unlikely to drive a substantial change in the ionization state of the disk and envelope.

\section{Conclusion} \label{sec:conclusion}
We present the first high-energy-resolution measurement of the Fe K$\alpha$ line profile of the Class~I protostar Elias~29 with XRISM/Resolve.
Although the photon statistics are limited, the profile hints at an additional component with an energy shift of $-6^{+2}_{-2}$~eV relative to the neutral emission.
If real, this component could reflect fluorescent emission from a range of low-ionization Fe charge states in the disk and/or envelope, potentially including ions with $q=7$--$8$.
Within the adopted disk and envelope model, our calculations do not produce a substantial population of $q=7$--$8$ Fe ions through X-ray photoionization and Galactic cosmic-ray ionization alone.
If Fe ions with $q=7-8$ indeed contribute to the additional component, this may suggest that stellar energetic particles play a significant role in the ionization of the disk and envelope.
Jet motion also remains a possible origin of the redshift, and future JWST observations could help test this interpretation.

\begin{acknowledgments}
This research has made use of data and/or software provided by the High Energy Astrophysics Science Archive Research Center (HEASARC), which is a service of the Astrophysics Science Division at NASA/GSFC.
This research is supported by JSPS KAKENHI grant No. 24KJ1483 (S.I.) and No. 25K07367 (Y.O.).
T.E. was supported by the JST, Japan grant number JPMJFR202O (Sohatsu) and JSPS KAKENHI Grant Number 26H02075.
S.N. is grateful for support from MEXT/JSPS grants-in-Aid for Scientific Research (KAKENHI) grant Nos. JP23K13155 and JP24K00674, and the Start-up Research grant as one of the University of Tokyo Excellent Young Researchers 2024.
We thank Shinya Yamada (Rikkyo University) and Yutaro Nagai (Kyoto University) for their useful discussions.
ChatGPT (OpenAI) 6 was used to assist with English-language editing, grammar correction, and the development and debugging of portions of the analysis code. 
All code and text, assisted by AI, were reviewed and verified by the authors.
\end{acknowledgments}

\begin{contribution}
S.I. led the observing campaign, performed the data analysis and simulations, and wrote the initial draft of the manuscript. T.E., Y.O., S.T., H.U., Y.N., K.F., S.N., H.W., M.Y., and T.G.T. contributed to the data analysis, interpretation of the results, scientific discussions, and manuscript preparation. H.O. and R.T. provided the MONACO simulation code and assisted with the simulations. M.N. assisted with the data reduction.
\end{contribution}

%
\facilities{XRISM \citep{Tashiro_2025}}

\software{HEAsoft 6.36 \citep{heasoft_2014}, Xspec 12.15.1 \citep{1996ASPC..101...17A}, SKIRT v9 \citep{Vander_2023, Vander_2024}, MONACO v1.9 \citep{Watanabe_2006, Odaka_2011, Odaka_2016}, Cloudy v25.0.0 \citep{Ferland_1998, Ferland_2017, Gunasekera_2025}
          }


\appendix

\begin{figure*}[]
 \begin{center}
  \includegraphics[width=16cm]{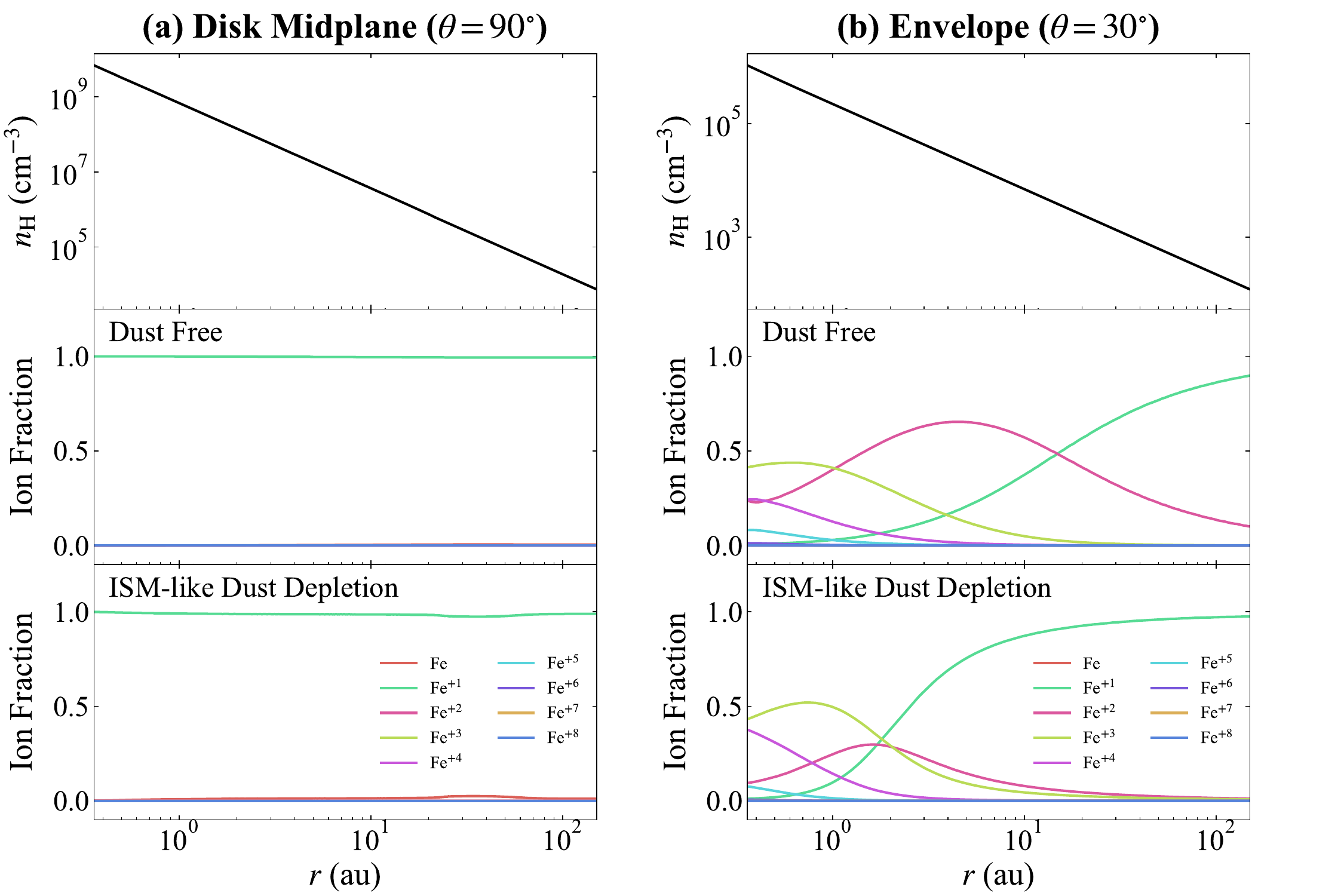}
  \caption{Fe ion fractions calculated with Cloudy for the $i_{\mathrm{d}}=90^\circ$ case as a function of distance from the central star.
  Panel (a) shows the disk midplane ($\theta=90^\circ$), and panel (b) shows the envelope ($\theta=30^\circ$).
  In each panel, the top subpanel shows the hydrogen number density, while the middle and bottom subpanels show the Fe ion fractions calculated without dust grains and with ISM-like dust grains, respectively.
  The colored curves represent Fe charge states from neutral Fe to Fe$^{+8}$.
  \label{fig:IonFraction_dust}}
 \end{center}
\end{figure*}

\section{Effects of Dust on Fe Ionization}
\label{sec:dust}

In the main text, we presented dust-free Cloudy calculations as an approximate upper-limit case for gas-phase Fe ionization, neglecting additional X-ray attenuation by dust grains.
For comparison, we also performed calculations including ISM-like dust grains using the \texttt{abundances ISM} command in Cloudy, which accounts for the depletion of refractory elements, including Fe, from the gas phase as a reference model \citep{Cacciapuoti_2025}.
The gas-phase Fe abundances relative to hydrogen were
$(\mathrm{Fe/H})_{\mathrm{gas}}=2.82\times10^{-5}$ \citep{Holweger_2001} and
$6.31\times10^{-7}$ for the dust-free and ISM-like dust models,
respectively.

Figure~\ref{fig:IonFraction_dust} compares the calculated gas-phase Fe ion fractions for the dust-free and ISM-like dust models at $i_{\mathrm{d}}=90^\circ$, along the disk midplane ($\theta=90^\circ$) and through the envelope ($\theta=30^\circ$).
In the disk midplane, the gas density is sufficiently high that X-rays are strongly attenuated even without dust grains.
Consequently, Fe$^{+1}$ dominates in both models, and the ion fractions show little difference.
In contrast, the inclusion of dust in the envelope shifts the Fe ionization balance toward lower charge states.
This difference can be attributed to the combined effects of Fe depletion into dust grains, additional X-ray attenuation by dust, and recombination processes involving dust grains \citep{Rab_2018}.
Neither model produces a significant population of Fe$^{+7}$--Fe$^{+8}$.

Finally, Fe-bearing compounds in dust grains may also produce fluorescent Fe K$\alpha$ emission with line energies and widths modified by chemical effects \citep[e.g.,][]{Kawai_1994, Baydas_2012}.
The present calculations consider only the ion fractions of gas-phase Fe and do not quantify the relative contributions of gas and dust to the fluorescent emission.
A quantitative assessment of this possibility would require detailed modeling of Fe K$\alpha$ fluorescence from dust grains, which is beyond the scope of this work.

\begin{figure*}[]
 \begin{center}
  \includegraphics[width=16cm]{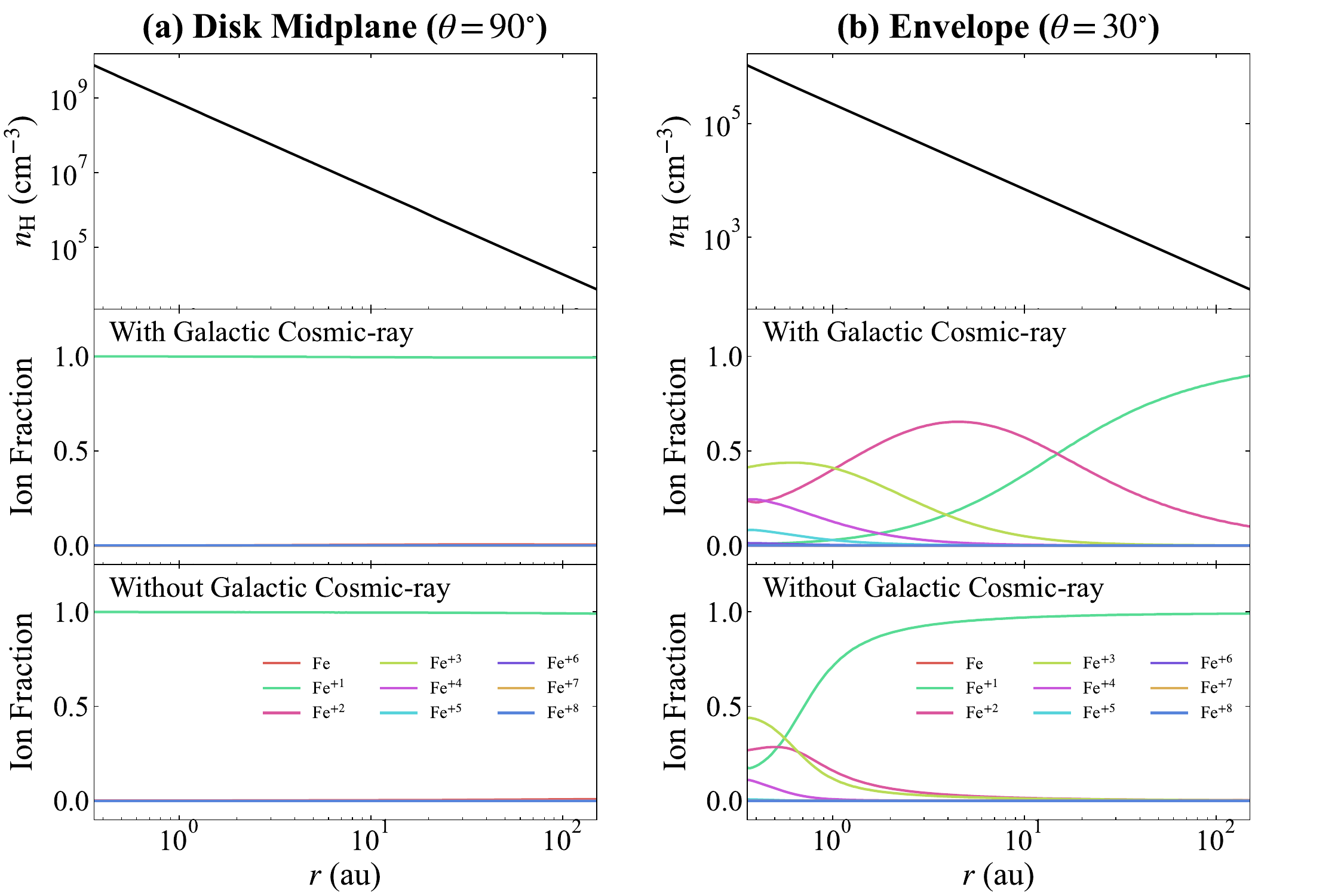}
  \caption{Fe ion fractions calculated with Cloudy, assuming a dust-free model, for the $i_{\mathrm{d}}=90^\circ$ case as a function of distance from the central star. Panel (a) shows the disk midplane ($\theta=90^\circ$), and panel (b) shows the envelope ($\theta=30^\circ$). In each panel, the top subpanel shows the hydrogen number density, while the middle and bottom subpanels show the Fe ion fractions calculated with and without Galactic cosmic-ray ionization, respectively. The colored curves represent Fe charge states from neutral Fe to Fe$^{+8}$.
  \label{fig:IonFraction_CR}}
 \end{center}
\end{figure*}

\section{Contribution of Galactic Cosmic Rays to the Iron Ionization State}
\label{sec:cosmic_ray}

To examine the contribution of Galactic cosmic rays to the ionization state of Fe, we repeated the Cloudy calculations with and without cosmic-ray ionization for the $i_{\mathrm{d}}=90^\circ$ case.
We adopted the standard Galactic cosmic-ray background using the \texttt{cosmic rays background} command in Cloudy, corresponding to ionization rates of $2.0\times10^{-16}$~s$^{-1}$ for atomic hydrogen and $4.6\times10^{-16}$~s$^{-1}$ for molecular hydrogen \citep{Glassgold_1974, Indriolo_2007}.
Figure~\ref{fig:IonFraction_CR} shows the resulting Fe ion fractions as a function of the distance from the central star along the disk midplane ($\theta=90^\circ$) and through the envelope ($\theta=30^\circ$). 

Along the disk midplane, Fe is almost entirely present as Fe$^{+1}$ throughout the calculated radial range, irrespective of whether Galactic cosmic rays are included or not. 
The high gas density in the disk midplane therefore keeps Fe in a low-ionized state, and the inclusion of cosmic-ray ionization has little effect on the resulting ion fractions.
In the innermost region of envelope at $r\lesssim1$~au, the Fe ion fractions are similar with and without Galactic cosmic rays. This indicates that X-ray photoionization from the central star dominates the ionization balance in this region, where the incident X-ray flux is still sufficiently high. 
At larger radii, $r\gtrsim1$~au, the ion fractions obtained with and without Galactic cosmic rays increasingly diverge. 
As X-rays propagate through the surrounding material, their flux is reduced by absorption, and their contribution to the ionization balance becomes progressively smaller. 
Galactic cosmic rays therefore become the dominant ionization source in the outer envelope and determine the residual Fe ionization state there.

These calculations demonstrate that the relative importance of the ionization mechanisms depends strongly on both location and density. X-ray photoionization primarily controls the Fe ionization state in the inner envelope, whereas Galactic cosmic rays become increasingly important in the more distant, X-ray-shielded regions. In contrast, neither mechanism produces a substantial population of the Fe$^{+7}$--Fe$^{+8}$ ions suggested by the observed Fe K$\alpha$ emission. 
Furthermore, the actual Galactic cosmic-ray ionization rate in the circumstellar
environment may be lower than the adopted standard background
value because of modulation by stellar winds and magnetic fields
\citep{Cleeves_2013}.

\begin{figure*}[]
 \begin{center}
  \includegraphics[width=18cm]{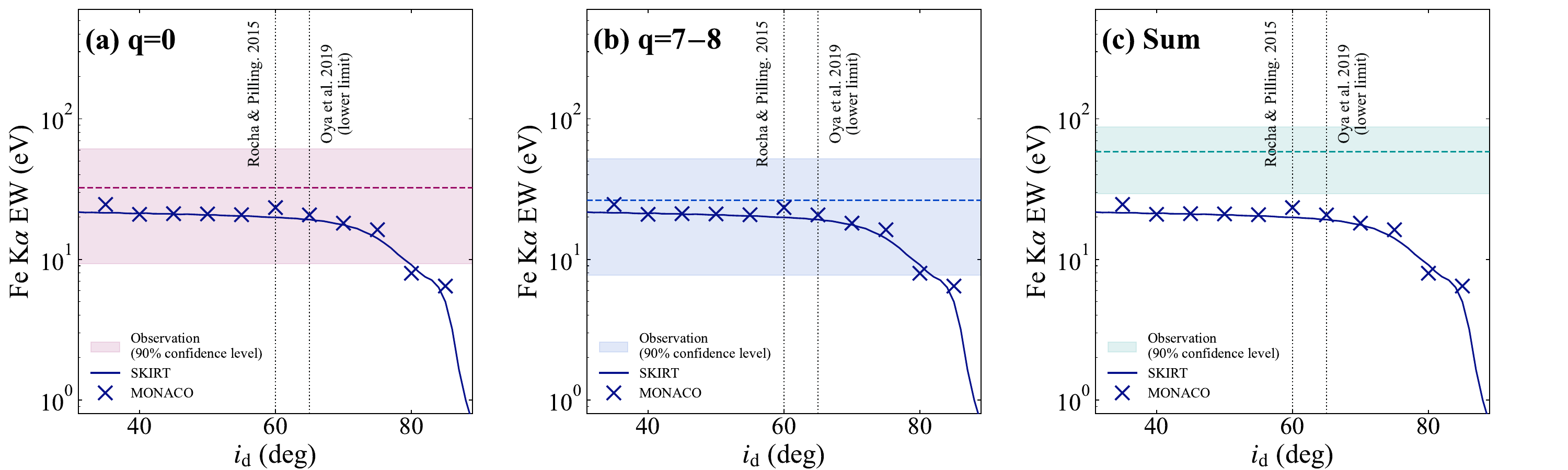}
  \caption{Comparison of the calculated Fe K$\alpha$ equivalent widths with the observed values for (a) the neutral component, (b) the low-ionized component, and (c) their sum. The solid lines and crosses show the results of the SKIRT and MONACO calculations, respectively. Note that the calculated equivalent widths are identical in all three panels.
  \label{fig:inclination}}
 \end{center}
\end{figure*}

\section{Disk inclination angle and 3D radiative transfer calculation}
\label{sec:inclination}
We attempted to constrain the disk inclination angle from the observed equivalent width of the Fe K$\alpha$ emission by performing three-dimensional radiative-transfer calculations with SKIRT v9 \citep{Vander_2023, Vander_2024} and MONACO v1.9 \citep{Watanabe_2006, Odaka_2011, Odaka_2016}. Both SKIRT and MONACO are three-dimensional radiative-transfer codes based on Monte Carlo solvers and have been applied to a wide variety of X-ray sources, including X-ray binaries \citep{Tomaru_2018, Tomaru_2020, Tomaru_2023, Tomaru_2024, Mochizuki_2024, Tomaru_2026}, white dwarfs \citep{Tsujimoto_2024}, symbiotic stars \citep{Toala_2024, Toala_2025}, colliding-wind binaries \citep{XRISM_2026}, active galactic nuclei \citep{Hagino_2015, Mizumoto_2019, Mizumoto_2021, Uematsu_2021, Fujiwara_2026a, Fujiwara_2026b}, and stellar flares \citep{Inoue_2026a, Inoue_2026b}. One limitation is that, as of 2026 September, the latest versions of both SKIRT and MONACO treat low-ionized Fe K$\alpha$ emission as neutral Fe K$\alpha$ emission. 
Although MONACO includes a model for photoionized plasma, Fe ions with ionization degrees lower than Ne-like ($q=16$) are treated as neutral Fe \citep{Tanimoto_2025}.
Therefore, these codes cannot separately reproduce the observed $q=0$ and $q=7$--$8$ Fe K$\alpha$ components.

We performed the calculations using the same SED and density structure adopted in the Cloudy calculations (Section~\ref{subsubsec:setup}). 
Figure~\ref{fig:inclination} compares the calculated Fe K$\alpha$ equivalent widths with the observed values. The SKIRT and MONACO calculations yield consistent results.
Since SKIRT and MONACO effectively treat Fe K$\alpha$ emission only as arising from neutral Fe, whereas the observation resolves both neutral and low-ionized components, it is not straightforward to determine which observed equivalent width should be compared with the calculations. We first consider the neutral ($q=0$) component. As shown in Figure~\ref{fig:inclination}a, the calculated equivalent widths are consistent with the observed value over most of the inclination-angle range, whereas the observed Fe K$\alpha$ emission cannot be reproduced for an extremely edge-on configuration ($i_{\mathrm{d}} > 80^{\circ}$). We next compare the calculations with the sum of the observed equivalent widths of the neutral and low-ionized Fe K$\alpha$ components. As shown in Figure~\ref{fig:inclination}c, the calculated equivalent widths are smaller than the observed value at all inclination angles.

These results indicate that a direct comparison with the present Monte Carlo radiative-transfer calculations is difficult because the codes do not distinguish among the low-ionized Fe charge states suggested by the observation. 
Nevertheless, under the adopted neutral-Fe approximation and disk geometry, even the observed equivalent width of the neutral ($q=0$) component is difficult to reproduce in an extremely edge-on configuration.
In addition, the present Monte Carlo calculations do not account for the presence of dust grains.
Since dust can enhance the Fe K$\alpha$ equivalent width \citep{Gohil_2015}, this effect may also contribute to the observed equivalent width.


\bibliography{sample701}{}
\bibliographystyle{aasjournalv7}



\end{document}